# Detecting microplate batch effects during closed-loop experiments in AI self-driving laboratories

Kapur, Maia[1,2]
Stone, Bram[2]
Cintolesi, Angela[1,2]
Boe, Timothy[1,2]

[1]Environmental Molecular Sciences Laboratory, Pacific Northwest National Laboratory, 3335 Innovation Blvd, Richland, WA, USA
[2]Integrated Discovery Sciences Directorate, Pacific Northwest National Laboratory, 3335 Innovation Blvd, Richland, WA, USA

Corresponding author: Maia Kapur (maia.kapur@pnnl.gov)

## Abstract

Many self-driving laboratories (SDLs) for the life sciences conduct experiments in multi-well plates, presenting the risk of plate-to-plate variation (“batch effects”). These effects impact how well artificial intelligence-based algorithms automatically select new experiments. However, the field does not yet have diagnostics with known error rates for monitoring closed-loop experiments for batch effects, despite several common techniques for pre-processing plate data. We explore how batch effects, and standard ways of correcting for them, change outcomes in an AI-driven SDL, and the detection performance of 37 candidate diagnostics. We built a closed-loop simulator calibrated to published wet-lab data. We ran 27,000 campaigns crossing batch effect levels, pre-processing methods and learner–acquisition architectures including BacterAI and ART and scored diagnostic performance as well as total regret (missed discoveries versus a baseline). We found that data pre-processing methods impaired model accuracy and performance as much as the batch effect. For example, per-plate centering removed the batch effect but cost ART a fixed 19% of discoveries at every magnitude, including zero, by discarding real between-cycle signal. Rank-based diagnostics detected batch effects in every pipeline. Interval-based diagnostics tracked losses in target variables only for learners without an explicit plate term. Whether a diagnostic reads raw or processed data therefore decides what it detects, so the trigger points for each diagnostic should be specified for individual architectures (or a uniform processing approach determined). Closed-loop simulation may supply the context-specific null distributions needed to choose a correction strategy and deploy live monitors in autonomous biological laboratories.

# 1. Introduction

Self-driving (SDL) or autonomous laboratories are increasing in popularity with applications spanning chemistry, materials science, and biology. In the closed-loop design-build-test-learn (DBTL) cycle, a learner function is fit to accumulated observations, ranks candidate designs for the next experiment according to an acquisition function, runs the highest-ranked experiment(s), and consumes the results for the next round. The learner and acquisition functions may be neural-network based numerical algorithms and/or include natural language inputs (jointly referred to here as “AI”); this study is chiefly interested in DBTL-based SDLs for the biological and life sciences, with a focus on numerical architectures for experimental recommendation. Such platforms have characterized microbial metabolic requirements without prior biological knowledge (1), and orchestration and benchmarking frameworks have quickly followed (2–4). These systems enable rapid experimental results, often at a faster speed than those results can be evaluated.

However, the field has not reached consensus around exactly how the reliability of autonomous experiments should be verified while they execute, despite increasing calls to develop systems for assuredness, validation, and verification (e.g., 11). This is concerning given that recursive experiments can be costly and are often used in multi-institutional settings, meaning that downstream stakeholders would benefit from a formal quantification of the reliability of experimental results both within and across campaigns. Standard metrics such as acceleration and enhancement factors or area under the discovery curve (6) are computable only after a campaign ends and cannot quantify whether the uncertainties and intermediate decisions made were reliable at the time. Defining these assurance metrics is challenged by well-described sources of uncertainty in biological experimentation such as batch effects. If batch effects hinder AI’s ability to recommend experiments, they may result in sub-optimal performance of the SDL, including wasted experimental resources, un-reproducible findings, or fewer discoveries, which is why they have been a focus for biological research, especially in automated settings.

Plate offsets are one instance of batch effects: subgroups of measurements that behave differently for reasons unrelated to the biological variables of interest, such as the day an experiment was run, the technician who ran it, or even the lot number of the reagents, plates or instruments used in that batch (7). For experiments growing cell cultures, variations in pre-culturing timelines or conditions are a significant source of batch effects (8). Batch effects may also emerge as the environment fluctuates in the building or room that the SDL inhabits. For example, full-media controls from a wet-lab campaign run by the authors showed small plate-to-plate differences in most runs (SD $\leq 0.07$ of full-media growth) but, in one run where incubator-side evaporation depressed half the plates, plate means fell to 0.25–0.45 of full-media growth (SD 0.39, shown in Supporting Information). While SDL designs vary, many are composed of multiple instruments, and thus plates may be exposed to heterogenous temperature and humidity conditions when moving between incubation and data acquisition instruments, potentially magnifying the well-known issues of lid condensation and sample evaporation (9).

High-throughput screening (HTS) has thus long contended with plate offsets, correcting plate-to-plate and within-plate positional effects either against designated control wells or against each plate's own sample distribution (10), and more recently by sharing statistical strength across plates in a joint model (11). Unfortunately, such corrections rest on assumptions that aren’t true in the adaptive-experiment setting. Sample-based normalization assumes that most designs on a plate are inactive and can serve as their own reference (10). The removal (i.e., via averaging) of batch effects will bias, and typically deflate, real group differences when experimental designs are unbalanced (10), leading Leek (7) to recommend distributing batches at the design stage. This approach contrary to the construction of a DBTL campaign, since the acquisition function decides which designs should share a plate within a cycle, and deliberately concentrates later cycles on designs predicted to perform well, or on novel designs that have not been encountered in previous runs. *Batch* is therefore confounded with *design* in every autonomous campaign, and the consequences of a data pre-processing method cannot be understood as directly in DBTL campaigns as they are in the HTS or genomics literature.

Furthermore, autonomous DBTL systems are characterized by many modular parts: unique instruments and physical equipment; interchangeable experiment recommendation algorithms; various plate configurations, organisms, or molecules examined. This makes it challenging to disentangle the performance impacts of choosing one configuration over another, and even more so to develop a standard suite of diagnostics, or performance thresholds, that could be used for live monitoring. One seemingly obvious candidate for this problem is calibration (12,13), which has been recently shown to be weak for the SDL context. Foldager et al. (14) show that calibration error is not associated with performance within model types and that recalibration cannot improve regret, and Dale et al. (15) claim that in-distribution-optimized recalibration can make materials active-learning worse than random. Similar to the problems facing batch-effect correction, the statistical assumptions underlying *marginal* calibration are violated because DBTL campaigns do not produce random designs: they deliberately select designs that differ from the accumulated data, in the hope of finding better ones. This means that accuracy on a random-held-out subset does not represent the real design space (16), leading to a ‘feedback covariate shift’ (17) and promising explorations into the multi-step case that requires a known, stochastic query policy (18). Therefore, the community-standard diagnostic (calibration) is thus evaluated in parameter spaces where the model is not asked to perform, and is insufficient to detect overconfidence (i.e., overspending of experimental budget) while a campaign is in progress. This motivates evaluating calibration prospectively alongside diagnostics that do not depend on the model’s emitted uncertainty within a formalized framework for evaluating their performance before they are deployed as live monitors.

This paper approaches this challenge for the self-driving laboratory with the claim that closed-loop simulation is the key to rigorous performance evaluation and diagnostic development for the life sciences. A simulation-based evaluation apparatus allows researchers to control and quantify how aspects of the system (process error, observation error, model architecture selection and specification, and more) influence the severity and detectability of undesired outcomes. This approach has been employed by several fields confronting a structurally identical problem. Industrial fisheries science, for example, has instrumented this evaluation framework for over three decades (19,20) and provides a useful comparison to SDLs for biological discovery for several reasons. Firstly, the size of a fish population is subject to biological process noise and can never be perfectly observed, much like microbial growth in a plate well measured by an instrument. The time and cost of doing surveys precludes large datasets, in the same way that biologists can’t simply synthesize magnitudes of more data to improve model performance. Furthermore, most fish populations are subject to human exploitation, meaning that the observations returned from the system are themselves influenced by intervening actions, so defining an unaffected or null distribution of any quantity pertaining to the system cannot be done empirically. In response, industrial fisheries managers use closed-loop simulation is performed across a reference set of plausible landscapes to establish the risks and operating characteristics of an entire procedure before taking action on the real biological system. This allows researchers to develop diagnostics and test them to understand their known power, false-positive rates, and appropriate thresholds that should lead to escalation (21). This evaluative framework has been specifically deployed to ask whether routinely-used diagnostics detect the misspecifications they are assumed to detect (22) and guide procedural decision-making for billions of dollars of fishery resources under diverse sources of uncertainty (23–27, among many others). This evaluation framework is a natural fit for the question around diagnostic performance in the biological SDL.

Here we use plate offsets as a worked example of batch effects in a biological SDL, rather than as a general benchmark of uncertainty quantification. We built a closed-loop simulator calibrated to a published microbial growth screen (1) and used it to ask three questions. First, what does each common way of aggregating plate data cost in target variables, with and without an underlying offset? Second, which diagnostics computable *during* a campaign detect the offset, and does their detection track losses in the target variables? Third, do the answers depend on the learner-acquisition architecture? We address these across three architectures, including two published recommenders, BacterAI (1) and A Recommendation Tool (ART, 28), and report each diagnostic's detection power and false-positive rate against simulated null distributions. The results are directly useful to those choosing among data-processing steps and recommendation models for biological SDLs, and the approach extends to other sources of systematic error whose cause is not known in advance.

## 2. Methods

### *2.1 Simulation overview and dimensions*

We ran a closed-loop simulation study to mimic a complete autonomous experimental loop cultivating bacteria in plates (landscape, measurement, surrogate and acquisition; Figure 1). The design space for an “experiment” was defined by the binary presence or absence of amino acids (20 total, 4 essential always present) as presented in the original BacterAI publication (1). For each simulated scenario (Table 1), we varied

a) the severity of the plate offset effect, defined by one of six normal standard deviations ranging from 0 to 2, and

b) which of three techniques were used to aggregate plate data before passing it to the experimental design model, and

c) the modeling framework used to design experiments, including two published learner-acquisition architectures (BacterAI and ART) and our own conjugate linear model (CLM; Section 2.5). Each of the 18 combinations of plate offsets and aggregation methods is called a “scenario” and ran using 500 stochastic replicates for a total of 9,000 experimental loops per model architecture (27,000 in total). Each experimental loop comprised 10 cycles, each with seven plates of 48 experimental wells (336 wells per cycle) plus three full-media control wells per plate that did not count towards the experimental budget.

After the experiments ran, we quantified microbial growth, the number of “discoveries” (the number of experimental designs that resulted in growth in the top 5% of all designs) and how well the campaign’s final model separated growing from non-growing media across the entire design space. These metrics allowed us to compare the performance of various configurations against one another, contextualize how well quantitative diagnostics could detect that a given configuration was performing poorly, and establish a performance baseline. We recorded 37 candidate diagnostics plus 5 descriptors at every cycle, including deployable checks that used observed quantities only (observed growth and predictive variance), those that referenced the landscape values, and rank-related diagnostics. All simulation was run on the Tahoma mid-performance computing cluster at the Environmental Molecular Sciences Laboratory in Richland, Washington, USA (36 cores and ~372 GB RAM per node). Simulation runs totaled ~595 node-hours (~21,400 core-hours). Nearly all of this (~580 node-hours) went to ART, whose ensemble step samples the posterior by MCMC, leading to about ~2.3 h per ART experimental loop on average, against ~3.5 min for BacterAI (~15 node-hours in total) and ~3 s for the CLM (<1 node-hour).

## *2.2 Landscape and Validation*

We built a custom landscape model that simulated a biological population growing in a plate well. It was necessary to build this model because the surrogate or learner models from pre-existing experimental recommendation tools we used in this study do not have explicit representations of the components we were interested in manipulating, particularly plate offsets and observation error. BacterAI (1) has no parametric variance model; its uncertainty is the disagreement among 25 bootstrap-resampled neural networks reported as the predictive standard deviation with no decomposition into observation noise and epistemic components. ART (28) does decompose uncertainty by propagating weight covariance and modeling residual variance, but both terms are estimated from data at each cycle rather than set as controllable hyperparameters. Evaluating the impacts of plate offset terms on overall performance and diagnostic robustness required a generative model in which we could control these terms explicitly.

The landscape latent truth (the terminal optical density-measured growth a design *would* produce, if we could measure it with zero noise and no plate-to-plate variation) is a combination of main and pairwise effects (how each ingredient individually and in pairs affects growth). This approach is common across combinatorial Bayesian optimization (29). We controlled the grow/no-grow frontier, growth floor and growth ceiling (at which growth saturates) by a global epistasis term (30–32); we did not introduce ruggedness through random noise (e.g., Neidhart et al., 2014) because we wanted to specify it explicitly. We then applied an observation model to that truth to simulate assay noise arising from plate and well-to-well effects, as described in equations 1-4. A random seed indexed each realization of the landscape model together with all stochastic campaign elements, and configurations are compared only within a seed.

A medium $n$ is defined by the presence ($x_{nj} = 1$) or absence ($x_{nj} = 0$) of each of $d = 16$ non-essential amino acids $j$, coded $z_{nj} = 2x_{nj} - 1$. The organism’s four essential amino acids are present in every medium, and all $2^{16} = 65{,}536$ media form the candidate pool $\mathcal{P}$. Each medium $n$ has a latent growth score

$$\eta_n = \sum_{j=1}^{d} \beta_j \, z_{nj} + \sum_{j<k} \gamma_{jk} \; z_{nj} z_{nk} \tag{1}$$

where $\beta_j \sim \mathcal{N}(\bar{\beta}, \tau_{\text{main}}^2)$ is the effect of including amino acid $j$, with $\bar{\beta} = 0.6$ and $\tau_{\text{main}}^2 = 1$ so that most additions help, and $\gamma_{jk} = a_{jk} \, \tau_{\text{pair}} \, \tilde{\gamma}_{jk}$ is the interaction between amino acids $j$ and $k$, non-zero for a random $p_{\text{pair}} = 15\%$ of pairs ($a_{jk} \sim \text{Bernoulli}(p_{\text{pair}})$, $\tilde{\gamma}_{jk} \sim \mathcal{N}(0,1)$) and scaled by $\tau_{\text{pair}}$ so that interactions account for $\omega = 0.18$ of the variance in $\eta$ across media (Supporting Information, Eq. S.2.4); $\bar{\beta}$ and $\omega$ were obtained from the validation exercise described below.

The score is standardized across media, $u_n = (\eta_n - \bar{\eta})/s_\eta$, and true terminal growth $G_n$ is a floored function of it (a global-epistasis link; Otwinowski et al., 2018):

$$G_n = \frac{1}{\lambda\, G_{\text{ref}}} \ln\left[1 + e^{\lambda(u_n - u_0)}\right] \tag{2a}$$

$$y_n = \frac{G_n - \bar{G}}{s_G} \tag{2b}$$

where $u_0$ is the 58th percentile of $u$ (the growth threshold), $\lambda = 12$ sets how abruptly growth switches on above $u_0$, $G_{\text{ref}}$ scales growth so that the 99.9th-percentile medium has $G_n = 1$, and $\bar{G}$ and $s_G$ are the mean and SD of $G$ over $\mathcal{P}$. Below the threshold $G_n \approx 0$; above it, growth rises in proportion to $u_n - u_0$ with no ceiling. About 80% of media fall below Dama et al.’s (1) no-growth cutoff ($G_n < 0.25$). A “discovery” is then a medium in $\mathcal{D} = \{n \in \mathcal{P}: y_n \geq y_{(0.95)}\}$, where $y_{(0.95)}$ is the 95th percentile of $y$ over the space.

Well $i$, containing medium $n(i)$ on plate $p(i)$ in cycle $c$ ($c = 0, \ldots, C - 1$), returns

$$y_i^{\text{obs}} = y_{n(i)} + b_{p(i)} + \varepsilon_i \tag{3}$$

where $b_p \sim \mathcal{N}(0, \sigma^2_{\text{plate}})$ is an offset shared by all 48 wells on plate $p$, and $\varepsilon_i \sim \mathcal{N}(0, \sigma_0^2)$ with $\sigma_0 = 0.365$ is independent well-to-well noise. The simulator can also add a technician offset, gradual degradation of one ingredient’s stock $j^*$ by a total of $\Delta$ over the $C = 10$ cycles, and noise that grows with the mean; all three were switched off ($\sigma_{\text{tech}} = \Delta = \varphi = 0$). Each cycle runs $q = 336$ wells (seven plates), and each plate also carries three full-media control wells measured with Eq. 3; the three control wells do not count towards the well budget. All terms are in SD units of $y$; $\sigma_{\text{plate}}$ is the quantity varied across scenarios. Further details and equations for the landscape model are provided in Supporting Information.

We performed two validation exercises before running the study. First, we tested whether the landscape model’s functional form could reproduce real experimental results by fitting it to the complete-media wells of a real *S. gordonii* aerobic screen (1). These are the 2,521 of 4,368 designs that contain all four ingredients without which the organism never grew (arginine, phenylalanine, serine, tyrosine), of which 47% were non-growing (fitness < 0.25 of the full-media control). We fit the model using least squares with cross-validated penalties on 25 random 80/20 splits, and also tested a harder adaptive-sampling split where the model was trained on rounds 1-11 and predicted on rounds 12-13 (where the BacterAI model had selected the experimental design). We then used those fitted parameters over all $2^{16}$ media combinations to parameterize the landscape used in the study. We next assessed how well the CLM learner (Section 2.5) performed as an estimator by examining performance when the expected variance components matched the truth and with no plate offset ($\sigma_{\text{plate}} = 0$) at 500 experimental loops. For this assessment, each experiment drew from a pool of all 65,536 media, measured 3,360 wells, and held out 500 designs for prediction testing. At each cycle the CLM was refitted to all accumulated data and scored against the true growth of the held-out designs. For both validation exercises we report $R^2$, RMSE, residual bias (overall and by decile) and interval coverage. We also report AUC for the empirical fit and Spearman $\rho$ and top-5% error for the estimator. All results are scored in pairs with the same stochastic seed, wells, and landscape, so any degradation we report reflects the plate scenario rather than the learner’s baseline misfit.

### *2.3 Simulating Plate Offsets*

After values were set from the validation exercise, the only variable manipulated across scenarios in the landscape model was $\sigma_{\text{plate}}$, the standard deviation of the plate offset term $b_p$ (Eq. 3). We did not model drift in ingredient stocks ($\Delta = 0$). Within a stochastic replicate, the same plate draws were shared by all three aggregation methods, so the methods were compared on identical offsets. The plate offset term can be interpreted as any biological, physical, or technical mechanism by which plates run during the same cycle differ from one another for reasons other than modeled experimental conditions, such as strain contamination, temperature or oxygen gradients within a column, inconsistencies among or within plate brands, or any similar causes in combination. We examined six values for $\sigma_{\text{plate}}$ ranging from 0 (no variation among plates) to 2.

### *2.4 Data Aggregation Techniques*

We combined each of $\sigma_{\text{plate}}$ values with one of three methods of data aggregation, so that a scenario included one combination of $\sigma_{\text{plate}}$ and a data pre-processing step. These represent alternative methods a human scientist or agent could perform after a cycle completes to prepare the data for the experimental recommendation learner architecture. The methods we explored were: 1) naïve pooling, whereby the data were passed without further change to the learner, 2) center-per-plate, whereby the mean of the plate’s experimental wells was subtracted from each observation, and 3) normalize-to-control, whereby the average of the plate’s three control wells was subtracted from each observation (Figure 2b-d). The aggregation method was consistent across cycles within a scenario. The learner was therefore trained on one of

$$\tilde{y}_i = \begin{cases} y_i^{\text{obs}} & \text{naive pooling} \\ y_i^{\text{obs}} - \bar{y}_{p(i)} & \text{center per plate} \\ y_i^{\text{obs}} - \bar{y}_{p(i)}^{\text{ctl}} & \text{normalize to control} \end{cases} \tag{4}$$

where $\bar{y}_p$ is the mean of the experimental wells on plate $p$ and $\bar{y}_p^{\text{ctl}}$ is the mean of its three control wells. Here, the “normalize-to-control" method is taken as a representative case of using specific wells designed for plate-to-plate bias reduction. Different methods of aggregation are necessary depending on the research question and measurement mode (*e.g.,* standardizing against media blanks, leaving wells completely empty to measure their optical parameters, using blanks and positive controls to bound values from 0 to 1, and creating a standard curve for transforming plate reader output into a quantitative scale).

### *2.5 Learner-Acquisition Architectures*

Each combination of $\sigma_{\text{plate}}$ and data-aggregation method was run with three learner–acquisition architectures. Each architecture pairs a learner (a model that predicts growth from the data collected so far) with an acquisition rule (which chooses the designs to test next). All three ran the same loop. In each cycle, 336 designs were measured across seven plates and aggregated with the scenario’s method; the learner was then refit to all aggregated data so far, and the acquisition rule chose the next 336 designs. Because no learner has data before the first cycle, ART and the CLM began with 336 designs drawn at random from the pool, while BacterAI began with the cold-start procedure from its original publication (described below). The architectures differ in what they were built to do and in whether the learner’s uncertainty affects which designs are chosen:

1) BacterAI (1) was built to find the boundary between media that do and do not support bacterial growth, and to identify minimal media. Its learner is an ensemble of 25 neural networks, each trained on a resampled copy of the data, and its prediction is the ensemble average. Its acquisition rule starts from a complete medium and removes one ingredient at a time until predicted growth drops below the growth threshold (0.25 of the full-media control). It then adds the last medium predicted to grow and the first predicted not to grow to the batch. In half of these removal paths each ingredient is removed at random; in the other half, removals are chosen by simulating many random continuations and favoring those that keep growth going longest. The learner’s uncertainty plays no role in selection. For the first cycle, we used BacterAI’s cold start: a temporary copy of the network was trained on 1,000 made-up media with random growth values, random removal paths against its predictions filled the batch, and the copy was then discarded.
2) ART (28) was built to steer metabolic engineering toward targets such as product yield. Its learner combines seven standard machine-learning models into a weighted ensemble, and the weights are estimated by Bayesian sampling (ART’s eighth default model, an automated-pipeline search, was omitted for run time and reproducibility). Its uncertainty reflects both uncertainty in those weights and the error left over after fitting. We used ART’s default acquisition rule, which ranks candidates by predicted growth alone. The learner’s uncertainty plays no role in selection.
3) The CLM is our own learner, a conjugate Bayesian linear model with main effects, pairwise interactions, and explicit terms for well-to-well noise and plate offsets, matching the structure of the simulated landscape (Table 1). Its acquisition rule (an upper confidence bound) ranks candidates by predicted growth plus a bonus for uncertainty, so the learner’s uncertainty does affect selection. Including the CLM let us test whether a learner that matches the true error structure makes the diagnostics more informative.

We also ran a random baseline. It fits no learner and draws 336 new designs at random each cycle, using the same plate offsets, noise and seed as the matched runs. It does not depend on the learner or the aggregation method, so one baseline per $\sigma_{\text{plate}}$ and seed (3,000 in total) was shared by all runs. It serves only as the reference for one diagnostic, regret relative to random search (D16): a learner whose best observation falls below the baseline’s is doing no better than random search. No other target variables or diagnostics were calculated for the baseline, and it does not appear in the loss or power results.

### *2.6 Target Variables*

We calculated three metrics on the simulations, separately from the diagnostics described below, to contextualize diagnostic performance and handle differences in the intentions for each model architecture. First, we quantified mean growth as the average true growth score of the distinct media $\mathcal{N}$ an experimental loop measured, $\bar{Y} = |\mathcal{N}|^{-1} \sum_{n \in \mathcal{N}} y_n$. This metric is unitless and is standardized over all 65,536 media. Second, we computed “discoveries”, $Y = |\mathcal{N} \cap \mathcal{D}|$, the number of distinct media measured during an experimental loop that fell within the top 5% of the full design space ($|\mathcal{D}| = 3{,}277$ media; Eq. 2b). This measured success at the optimization task that ART and UCB-based acquisition are designed to pursue: finding the 5% of media with the highest $y$. Both metrics are scored against the landscape truth but evaluated only on media designs selected during the loop while fitting to noisy observations. Finally, we calculated how well the final model from a given experimental loop separated growing ($G_n \geq 0.25$) from non-growing media across the entire space (including media it never measured). This metric, called “map AUC”, is the probability that a randomly chosen growing medium receives a higher predicted value than a randomly chosen non-growing one and ranges from 0.5 (no better than chance) to 1 (perfect separation). It is computed from the final model’s predictions $\hat{\mu}_n$ and scored against the truth growth labels and is rank-based. We computed map AUC for every scenario but treated it as the primary outcome for the BacterAI investigation, whose native acquisition maps the boundary between growth and no growth rather than searching for the highest-growing media.

## *2.7 Diagnostics*

We computed all diagnostics *post hoc* using the records from each experimental loop. Most of them require neither access to the landscape model nor refitting, which reflects the realistic scenario that a diagnostic monitor would not know the truth about the experimental outcome. Each cycle’s predictions ($\mu_{n,c}$, $\sigma_{n,c}^{\text{epi}}$, $\sigma_{n,c}^{\text{pred}}$) were recorded before the next batch was measured, so every statistic reflects what the model believed at the time of batch selection. Cycle 0, which has no fitted model, was excluded. Interval-based scores keep the target and uncertainty consistent, and were computed in one or both of two pairings: a deployable pairing, which scores the aggregated observations the learner was trained on ($\tilde{y}_i$, Eq. 4) against $\sigma^{\text{pred}}$, which includes the assumed observation variance, on the measured batch $\mathcal{B}_c$; and an oracle pairing, which scores true growth $y_n$ against $\sigma^{\text{epi}}$ on a fixed holdout set $\mathcal{H}$ of 500 media. Statistics that use no interval are scored on the raw observations $y_i^{\text{obs}}$. The diagnostics we explored were as follows. Per-cycle values were summarized as the mean over scored cycles to give one statistic per campaign. Equations for all statistics are provided in Supporting Information 3.

1) Coverage statistics: Coverage at 50–95% nominal levels, interval ECE over 19 levels, PIT–Kolmogorov–Smirnov distance, Gaussian CRPS, and ECE within quartile bins of $\sigma$. Each was scored in the oracle pairing on $\mathcal{H}$, which stayed fixed across cycles; all except holdout coverage were also scored in the deployable pairing on the measured batch.
2) Uncertainty checks: These were computed on the batch the acquisition chose, in the deployable pairing and, for reference, the oracle pairing. They were coverage of the selected batch, whether the batch’s best design fell inside its own 90% interval, the slope of mean $\sigma$ on $\mathcal{H}$ across cycles, and drift and oscillation of estimated variance components.
3) Ranking fidelity: These do not use any measure of uncertainty. They were the Spearman correlation between $\mu$ and observed growth within the batch, top-$K$ precision, and a prospective rank correlation of each batch’s predictions (from the fit through the previous cycle) against its observed outcomes, pooled over all batches so far. They lag one cycle.
4) Exploration geometry (nearest-neighbor distances): These used design vectors only: the most one-sided ingredient in the measured history and mean nearest-neighbor Hamming distances (the number of ingredients that differ) within the batch and to the history. They were computed before measurement.
5) Outcome trajectory: Realized minus predicted improvement over the incumbent, change in the incumbent over a trailing window, and regret relative to a baseline policy. These lag one cycle and require a reference.

Power was calculated by splitting runs by seed into calibration and validation halves; on the calibration half, each diagnostic’s null median and critical value, the 95th percentile of $|x-m|$, were estimated, and we tabulated the proportion of times that a given statistic fell outside this interval cell for the validation seeds, by learner and diagnostic. Calibrated thresholds were compared with uncalibrated community rules (coverage within $\pm 0.05$ of nominal, ECE $< 0.05$, PIT-KS $p > 0.05$).

# 3. Results and Discussion

## *3.1 Validation of Landscape*

The landscape model reproduced the BacterAI screen well. Across 25 random splits (504 held-out designs each), it explained $R^2 = 0.79 \pm 0.02$ of held-out fitness (Spearman $\rho = 0.91$; RMSE = 0.17; MAE = 0.12, in units of full-media fitness, Figure 3a and 2b). Mean residual bias was 0.005 (range -0.010 to 0.021, Figure 3b), and no decile of predicted fitness was biased by more than 0.06 on average. It separated growing from non-growing designs with AUC = 0.95 (sensitivity 0.94, specificity 0.77, Figure 3b). Split-conformal 50/80/90/95% intervals covered 0.51/0.81/0.91/0.96 of held-out designs (Figure 3c). On the adaptive-sampling split (445 designs), performance degraded only modestly: $R^2 = 0.75$, AUC = 0.94, mean residual −0.03, 95% coverage 0.96 (Figure 3b and 2d). Projected over all 65,536 media, the fit implies a link steepness of 12.0 (Figure 3g), an interaction variance share of 0.17 (Figure 3f) and ~80% non-growing media. When used to recommend experiments, the CLM ranked unmeasured designs consistently well (Spearman $\rho = 0.89$ at cycle 1 to 0.92 by cycle 10, Figure 3b). Its error on the top-5% designs shrank from −0.74 to −0.04 y-SD as sampling concentrated there (Figure 3b). Global accuracy was moderate and stable: $R^2 = 0.77$ to 0.70, RMSE = 0.48 to 0.54 y-SD, and mean bias $\leq 0.08$ y-SD across cycles. The CLM has no link function, so it cannot represent the no-growth floor where ~80% of media sit. As a result, its residuals are structured by growth level (up to 0.7 y-SD in the worst decile), and its parameter-only 95% intervals undercover (0.70 to 0.35, Figure 3c). Together, these results indicated that the simulated landscape is biologically realistic. They also showed that the CLM, while not an unbiased estimator of growth everywhere, ranked designs reliably when the plate structure is correctly specified (Figure 3h), and could be used as a comparison against other learner-acquisition architectures.

## *3.2 How data aggregation affects input data*

The data aggregation methods we tested impact how directly batch effects (here, the variance in observed growth among plates) are passed to the learner. Plate offsets in the simulated landscape widened with $\sigma_{\text{plate}}$ as intended (Figure 2a). In naïve pooling, the entire plate offset is retained, and the data look untransformed (Figure 2b). The small spread at $\sigma_{\text{plate}} = 0$ reflects differences in batch composition between plates. The centering method forced every per-plate mean to exactly zero at all values of $\sigma_{\text{plate}}$ (Figure 3c). Because the offset is constant within a plate, it cancels completely, but real differences in mean growth between plates are removed along with it. Normalizing-to-control also removed the dependence on $\sigma_{\text{plate}}$ (Figure 3d). Per-plate means sat near -4, below the full-media control, with a constant residual spread at every $\sigma_{\text{plate}}$. That spread comes from assay noise in the three control wells, which is carried into every observation on the plate.

## *3.3 Target variable performance across scenarios*

We examined the relative loss in target variables (discovery regret and AUC of the grow/no-grow map for each scenario), focusing on discoveries for the CLM and ART architectures which pursue traditional optimization and map AUC for the BacterAI architectures. There were three patterns in the resultant loss surfaces (Figure 4). Under naïve pooling, ART and BacterAI underwent more loss with increased $\sigma_{\text{plate}}$. ART’s discovery loss rose from 0.8% at $\sigma_{\text{plate}} = 0$ to 18.4% at $\sigma_{\text{plate}} = 2$. BacterAI’s map loss was essentially zero below $\sigma_{\text{plate}} = 1$, then climbed to 0.021 at $\sigma_{\text{plate}} = 1.5$ and 0.041 at $\sigma_{\text{plate}} = 2$, close to ART’s. Centering split the two models. For BacterAI it matched the reference (map loss $<0.0001$ at every $\sigma_{\text{plate}}$). For ART it cost about 18% of discoveries and 0.21 of map AUC at every offset level, including zero. That loss comes from the method, not the offset. Finally, the CLM, which models plate offsets explicitly, loses nothing at any $\sigma_{\text{plate}} > 0$ under either method. Its only loss is from centering at $\sigma_{\text{plate}} = 0$, where its plate term has nothing to absorb.

### *3.4 Convergence statistics for ART*

ART’s level-1 NUTS sampler (4 chains, 10,000 draws) reported divergent transitions in 56% of fitted cycles (median 5 per fit), so 93% of ART campaigns (8,328/9,000) had at least one flagged cycle; $\hat{\text{R}}$ (max 1.012) and ESS were within thresholds in effectively every fit, and flagged campaigns showed no consistent discovery penalty, so all were retained. Bayesian convergence statistics were not applicable nor monitored for the other architectures.

### *3.5 Diagnostic performance across scenarios*

Two diagnostics had the highest detection power across scenarios (Figure 4): selected-batch coverage (“coverage_selected_90”), the fraction of the acquisition-selected batch that fell inside the model’s 90% predictive interval; and batch rank correlation, the Spearman $\rho$ between predicted and observed growth within a selected batch. For ART and BacterAI, the other diagnostics that compare observed values with predicted uncertainty (continuous ranked probability score, K-S PIT distance and interval-form expected calibration error) stayed near the nominal 0.05 under centering and control normalization at every offset level. Under naive pooling, CRPS was the most sensitive of these: BacterAI’s power was 0.97 at $\sigma_{\text{plate}} = 0.25$, where its map loss was still about zero. The other rank-based diagnostics (prospective rank correlation and precision at $k$) performed similarly to batch rank correlation; results for the remaining diagnostics are in Supporting Information. Because an offset can be present without reducing performance, and performance can be lost without any offset, we read each diagnostic against the loss in target variables for the same configuration (top row of Figure 4).

Selected coverage at 90% performed best for the CLM, but for the two published recommenders its value depended on how the data were processed. Under naive pooling it detected the offset for BacterAI with power 0.97 to 1.00 at $\sigma_{\text{plate}} \geq 0.5$, but reached a maximum of only 0.56 for ART. Under centering and control normalization it stayed at 0.05 to 0.08 for both, and its false-positive rate was 0.03 to 0.08 throughout. This diagnostic is therefore unlikely to be triggered unnecessarily, but for learners without a plate term it responds only when the offset reaches the learner untransformed, which is also where ART and BacterAI lost performance (Figure 4).

The batch rank correlation diagnostic was the most consistently sensitive across aggregation methods and model architectures: detection power increased with $\sigma_{plate}$ in every configuration, reaching 0.87 to 1.00 at $\sigma_{plate} \geq 1.5$, with false-positive rates of 0.04 to 0.09. Whether that power coincided with a loss depended on the pipeline. For ART, it was the best performing diagnostic across most values of $\sigma_{plate}$ under per-plate centering and normalization. Under naive pooling, its power rose with ART’s loss in discoveries: 0.07 at $\sigma_{plate} = 0.25$, where nothing was lost, 0.61 at 0.5 (2% loss), 0.99 at 1 (8%) and 1.00 at 1.5 and 2 (13% and 18%). Under centering, power rose with $\sigma_{plate}$ in the same way (0.09 to 1.00), but ART’s loss was a constant 19% at every offset level, including zero: the diagnostic tracked the offset, not the loss. For BacterAI, naive pooling was the only aggregation method that reduced map AUC, and it was also where batch rank correlation detected the offset earliest: power was 1.00 from $\sigma_{plate} = 0.5$, when map loss was only 0.001, well before it rose to 0.041 at $\sigma_{plate} = 2$. Under centering and control normalization, its power for BacterAI also increased monotonically with $\sigma_{plate}$ (0.08 to 0.13 at $\sigma_{plate} \leq 0.5$, 0.35 to 0.53 at 1, and 0.87 to 1.00 at 1.5 and above), but in these pipelines the offset cost BacterAI nothing.

### *3.6 Tradeoffs between aggregation and monitoring*

Together, these results show that the aggregation method determines not only how much a plate offset costs, but also whether a diagnostic alarms corresponding to that costs. Naive pooling passes the offset to the learner, and for ART and BacterAI it produced losses that grew with $\sigma_{plate}$; it was also the setting in which their alarms rose together with those losses. Centering and control normalization protected BacterAI from the offset entirely, yet batch rank correlation still fired at large $\sigma_{plate}$, so an alarm there marks an offset the pipeline had already absorbed. Centering protected ART from offset-dependent loss only by imposing a fixed loss that neither diagnostic could see. No aggregation method both minimized loss and kept alarms aligned with it, so the choice of aggregation method and the choice of diagnostics should be made together.

Whether a diagnostic detected a plate offset, and whether its detection power coincided with a loss in target variables, depended less on the diagnostic itself than on which data it reads. Rank-based diagnostics (batch and prospective rank correlation, precision at $k$) compare the model’s predictions with raw plate readings, so they detected the offset under every aggregation method and architecture, with power of 0.87 to 1.00 for $\sigma_{plate} \geq 1.5$ (Figure 4), whether or not discoveries or map AUC were reduced. Interval-based diagnostics (coverage of the selected batch, CRPS, PIT and interval ECE) instead compare the aggregated values the learner was trained on with the learner’s own predictive uncertainty. For the two published recommenders, which carry no plate term, these diagnostics were only triggered when the offset survived aggregation: under naive pooling (Figure 4), where target variable losses rose with the offset, and not under centering or control normalization, where the offset had been removed before fitting. This distinction accounts for most of the patterns in our results.

The choice of aggregation method mattered as much as the underlying offset. Per-plate centering removed the offset exactly but cost ART a fixed 19% of discoveries (18.6% to 19.2% across $\sigma_{plate}$, including zero). Centering subtracts each plate’s mean, which contains real growth differences as well as the offset; because greedy acquisition concentrates later cycles on high-growth media, those differences grow over the campaign, and centering discards them. The high-throughput screening and genomics literature anticipates this failure: sample-based plate normalization assumes most designs on a plate are inactive (Malo et al., 2006), and batch adjustment deflates real differences when groups are spread unevenly across batches (Nygaard et al., 2016), and an adaptive campaign, in which the acquisition function assigns designs to cycles, is maximally unbalanced. Normalization to control wells avoided both costs because its reference is fixed rather than estimated from the selected designs, but averaging three noisy controls adds a shared per-plate error of about 0.20 y-SD ($0.365/\sqrt{3}$) at every $\sigma_{\text{plate}}$, which our relative-loss metric cannot show because this method was fixed as the reference. In practice, platforms should run more than three controls per plate; one per row or column of a 96 well plate gives eight or 12, and SDL operators we consulted cite a minimum of around eight.

The split between rank and interval diagnostics mirrors one drawn in the machine-learning monitoring literature between distribution shifts that degrade a deployed model’s performance and those that do not, where a useful monitor should respond to the first and ignore the second (34). Neither category met that standard on its own. Rank diagnostics responded to the offset regardless of its consequences, and no diagnostic detected ART’s constant centering loss, because each diagnostic’s null was fitted within its own aggregation method at $\sigma_{\text{plate}} = 0$ and therefore treated that loss as the baseline. The CLM shows the same dependence on the null: under centering, its $\sigma_{\text{plate}} = 0$ null is itself a configuration that loses about 26% of discoveries, because its plate term is switched off; at $\sigma_{\text{plate}} > 0$ the plate term re-absorbs the shift that centering introduces, selected-batch coverage rises from 0.40 toward 0.65, and the two-sided test flags the recovery (power 1.00, Supporting Information). An alarm therefore reports a departure from the null configuration, not a loss in itself.

### *3.7 Rank and Interval diagnostics are most informative when used together*

The two diagnostic categories are more informative together than apart, provided the direction of an interval alarm is read as well as its occurrence. A rank alarm indicates that plates disagree; an interval alarm indicates that the model’s stated uncertainty no longer matches the data it is given, in either direction. Where the offset reached the learner, selected-batch coverage fell: the model was overconfident about data that carried the offset, and for ART and BacterAI under naive pooling this coincided with lost discoveries and map AUC. A rank alarm without an interval alarm therefore suggests an offset that has been handled by the pipeline, while a rank alarm together with falling coverage suggests an offset that is likely to reduce performance. Coverage can also rise, which signals the opposite mismatch: under control normalization the CLM, whose plate variance was matched to the true $\sigma_{\text{plate}}$, still expected plate-to-plate variation the pipeline had already removed. Its intervals widened, coverage rose from 0.78 to 0.88, and the two-sided test fired (power 0.97 at $\sigma_{\text{plate}} = 1$) even though its discoveries and map AUC were unchanged. That alarm is correct about the model, but says nothing about lost performance. Whether an alarm that precedes any loss, as CRPS did for BacterAI at $\sigma_{\text{plate}} = 0.25$, counts as early warning or oversensitivity depends on the response, and we suggest that alarms of this kind call for checking, such as inspecting control wells or re-running a plate, rather than stopping a campaign. Diagnostics may therefore need to be chosen, thresholded and interpreted for a specific architecture and pipeline, rather than transferred as a fixed panel.

These results also illustrate what closed-loop simulation offers autonomous life sciences laboratories that analysis of a single experimental loop cannot. The same offset can be handled at several points: in the data, by aggregation; in the model, by representing the nuisance explicitly, as the CLM’s plate random effect does and as multi-plate HTS models do by sharing strength across plates (11); or in the design, by randomizing plate layouts and distributing controls and batches across the groups being compared (Leek et al., 2010; Malo et al., 2006). The CLM’s explicit plate term protected it from losses under every aggregation method, but the same term made interval diagnostics fire after pre-processing had already removed the offset. The published recommenders have no such term, and their outcomes depended on a preprocessing step that is often treated as routine. Simulation lets a laboratory try each of these options, measure what each costs in its own target variables and under its own learner, and set diagnostic thresholds with known error rates before committing to a real experiment.

### *3.7 Limitations*

Our conclusions are conditional on a single simulation framework and a single fault. The landscape was calibrated to one organism and condition, and plate offsets were drawn independently for each plate, with no within-plate structure or drift. Two further limitations bear on interpretation. First, losses are expressed relative to control normalization, so the cost of that method itself, and any loss common to all pipelines, is not visible in Figure 4, and, as noted above, the diagnostics are blind to losses caused by the method itself. Second, every diagnostic was summarized as a mean over the campaign’s cycles and tested once. A live monitor would instead be evaluated after every cycle, and repeatedly applying a fixed-level test inflates its false-alarm rate (Podkopaev & Ramdas, 2022); deploying these diagnostics online will require sequential procedures, such as time-uniform confidence sequences, that hold the error rate across repeated looks. Finally, BacterAI’s predictive spread is an ensemble standard deviation with no observation-noise term, which changes the scale of its interval diagnostics but not their power against a simulated null.

## 4. Conclusions

For the life-science SDL community, the most immediate need is empirical. The magnitude of plate offsets on a given platform determines which column of Figure 4 a laboratory occupies, and it can be estimated from the control wells such platforms already run. Pairing such estimates with simulation would let community standards for monitoring specify not only which diagnostics to compute, but at what thresholds, for which architectures, and with what expected false-positive rate. The same pipeline extends directly to other sources of systematic error, to additional learners, and to target variables beyond discovery counts, including experimental cost. Our choice of discoveries and map AUC as target variables shaped which losses were visible; a campaign optimizing a different quantity could rank the same pipelines differently, and that dependence is itself something simulation can quantify before a real campaign is run.

## Author Contributions

Maia Kapur: investigation, methodology, data curation, formal analysis, visualization, writing—original draft, and writing—review & editing. Bram Stone: conceptualization, methodology, data curation, validation and writing—review & editing. Angela Cintolesi: conceptualization and writing—review & editing. Timothy Boe: writing—review & editing.

## Conflicts of Interest

There are no conflicts to declare.

## Data Availability Statement

For peer-review, used to perform the simulations and validation used in this study will be temporarily accessible at: *https://zenodo.org/records/25019698?preview=1&token=eyJhbGciOiJIUzUxMiJ9.eyJpZCI6ImM0MWJmNGI4LTY5MTktNDhhMC1iZDZhLTFmOGVjNDY0MTg2MyIsImRhdGEiOnt9LCJyYW5kb20iOiI0NmY0ZDg1YjYxOWI0OGFiZDdlMWZjM2IwZDA5ZjlhYSJ9.v8jgYGIIOEKWfe3psoKFe6TEsP83cJoi0KwI7oU2mn_LaFzl0YF1I3i6T5S4W4PHFtDATRuhjp7ocxYiLoeXkw*

Code used to perform the simulations and validation used in this study are available at: *https://github.com/mkapur-pnnl/sdl-offsets-trust*

## Acknowledgements

This research was performed with staff time funded by the Environmental Molecular Sciences Laboratory, a DOE Office of Science User Facility sponsored by the Biological and Environmental Research program under Contract No. DE-AC05-76RL01830. During the preparation of this manuscript/study, the author(s) used Claude Opus 5.5 for the purposes of code generation, monitoring HPC runs, figure and caption generation, creation of the summary tables and equations provided in the Supporting Information, and revision of the manuscript text. The authors have reviewed and edited the output and take full responsibility for the content of this publication.

The authors acknowledge Hector Garcia Martin and Apostolos Zournas of Lawrence Berkeley National Laboratory for providing access to the ART codebase, which was used in this study under license for non-commercial/academic use.

# Tables

| $\sigma_{plate}$ (plate offset variance term) | Learner | Acquisition | $\sigma_{plate}$ used in learner or acquisition? | Target variable |
| --- | --- | --- | --- | --- |
| 0, 0.25, 0.5, 1.0, 1.5, 2.0 | BacterAI (Dama et al. 2023): bagged neural network, 25 bootstrap MLPs (hidden layers 64-256-32, ReLU, Adam, 50 epochs); prediction = ensemble mean | BacterAI native: removal walks from full medium to the predicted growth frontier, half random and half rollout-guided (500 rollouts per step); frontier/beyond media fill the batch; ensemble SD unused; first batch from BacterAI’s cold start | No | *Map AUC*: AUC of the closing surface over all 65,536 media against true grow/no-grow (mapping) |
| " | ART (Radivojevic et al. 2020): stacked ensemble of 7 level-0 regressors (MLP, RF, SVR, KRR, KNN, GP, GBR) with Bayesian level-1 weights fit by NUTS | ART native at default alpha = 0: top 336 by predicted mean (pure exploitation) | No (calculated, but does not influence design choice) | *Y*: number of top-5% media (by true growth) found (optimization) |
| " | Conjugate Bayesian linear regression: intercept, 16 main effects, 120 pairwise interactions, priors matched to the truth, plus a plate random-effect block | Upper confidence bound (UCB): top 336 by mu + 2*$\sigma_{predicted}$, $\boldsymbol{\sigma_{predicted}}$ = sqrt(v_epi + $\sigma^2_{observed}$) | Yes (in learner: plate-effect prior variance fixed at the true $\sigma^2_{plate}$; acquisition: no) | *Y*: number of top-5% media (by true growth) found (optimization) |
| “ | None (uniform-random baseline; no model fitted) | Uniform random: 336 designs per cycle from the available pool; same seed, operating model and plate offsets as the paired campaigns; shared across learners and aggregation methods | No | None. Supplies only the running-best trajectory for *regret vs baseline* |

*Table 1. Experiments run for this study. Each learner was run at every true plate-offset SD ($\sigma_{plate}$, in units of the SD of true growth) crossed with three plate-aggregation methods applied to observations before fitting: naive pooling, per-plate centering, and normalization to a same-plate full-media control (the reference). All studies used the same design space and dimensions: 16 binary ingredients with the organism's essential amino acids always present, all 2^16 = 65,536 media enumerated (500 held out for scoring); a landscape of main effects and pairwise interactions (interaction share omega = 0.18, ~80% of media non-growing); 500 seeds x 10 cycles x 336 wells (3,360 wells per campaign) on 48-well plates (7 per cycle), with 3 off-budget full-media control wells per plate and a uniform-random first batch. Both target variables were computed for every campaign; the table gives each learner's primary one. 6 x 3 x 500 = 9,000 experimental loops per learner.*

# Figures

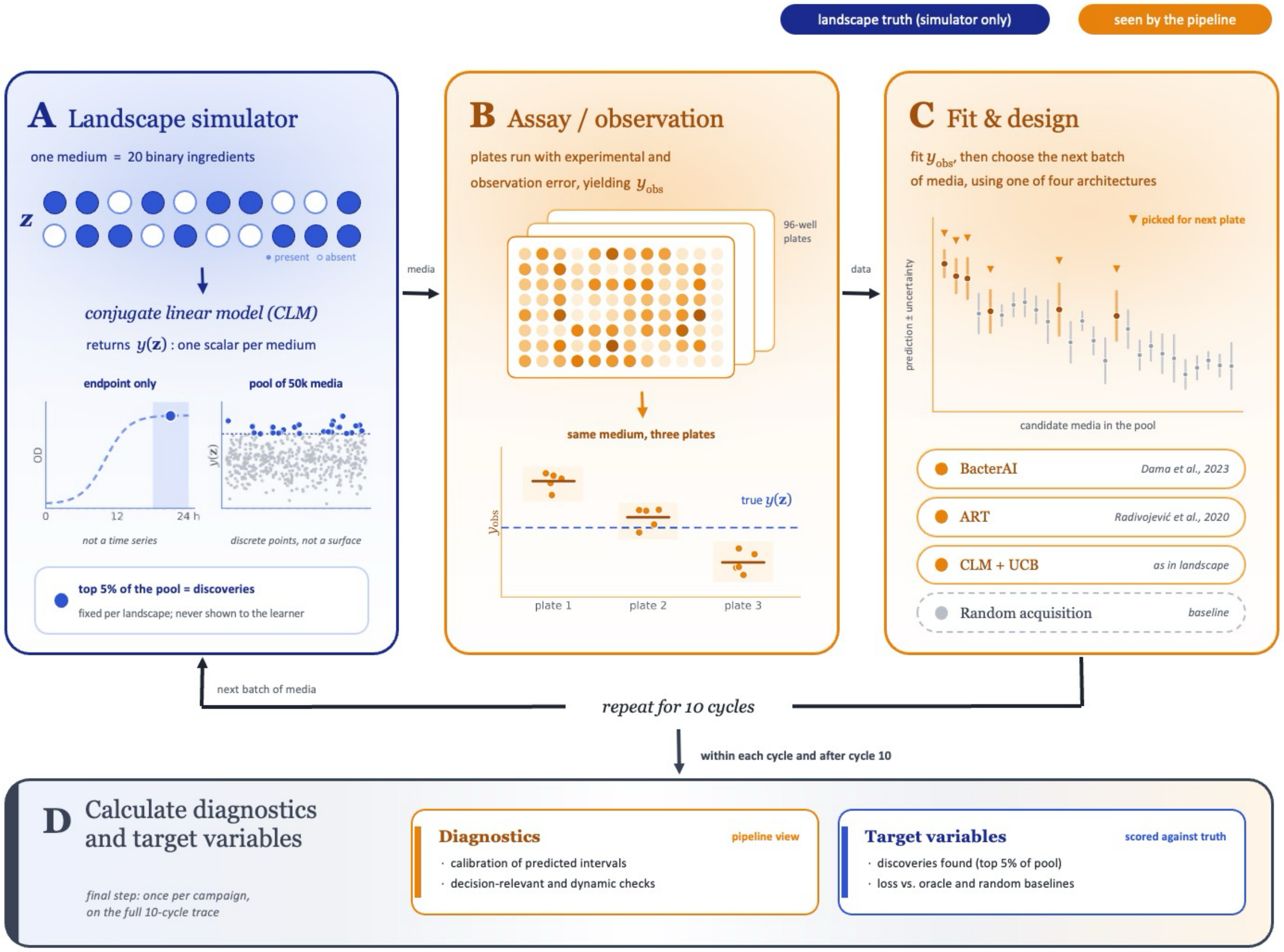

*Figure 1. Overview of the simulations undertaken for this study. A) a landscape simulator generates estimated growth given a medium and biological noise. B) An assay is run, introducing observation error and other sources of uncertainty, such as the plate offsets, to produce observed growth. C) One of three learner-acquisition pairs fits to those observations and recommends a new experiment, or a random baseline selects a random experiment. D) This process repeats for 10 cycles, during and after which diagnostics and target variables are calculated.*

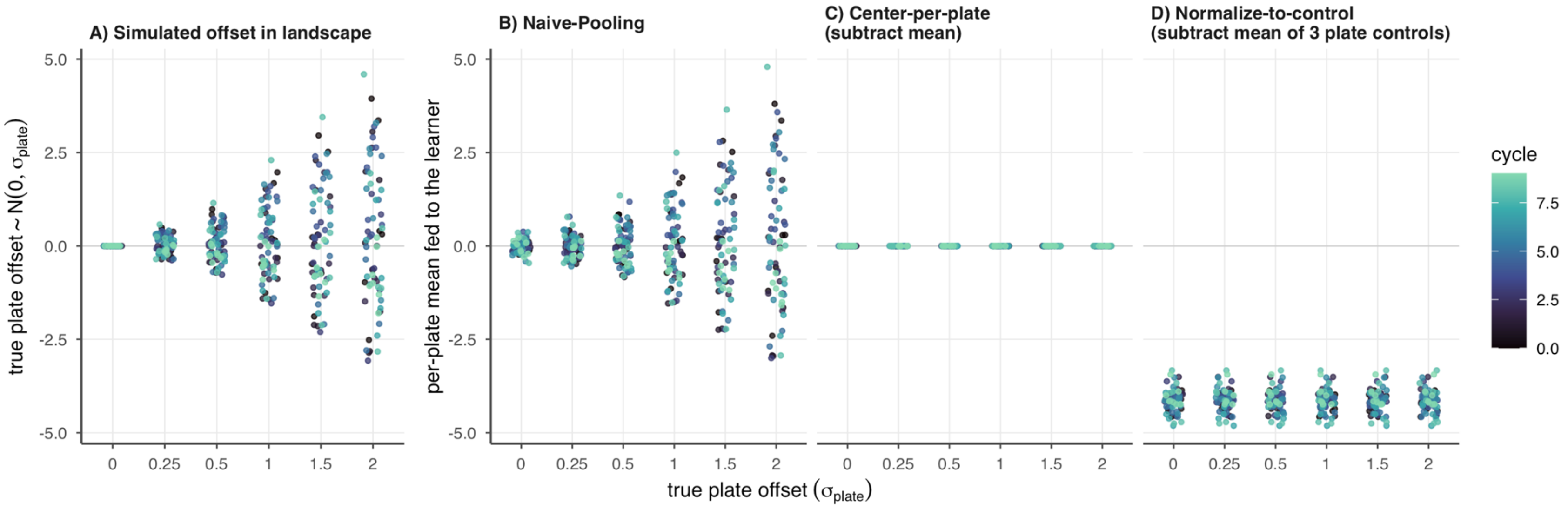

*Figure 2. Simulated plate offset values used in study for each of 10 experimental cycles and 6 underlying plate-offset terms (x axes). A) the true plate offset in the landscape, drawn from a normal distribution with variance given by the value on the x axis once for each plate before the loop begins. B) values passed to the learner under the naïve-pooling data aggregation method; C) as in B but for the center-per-plate data aggregation method; D) as in B but for the normalize-to-control data aggregation method.*

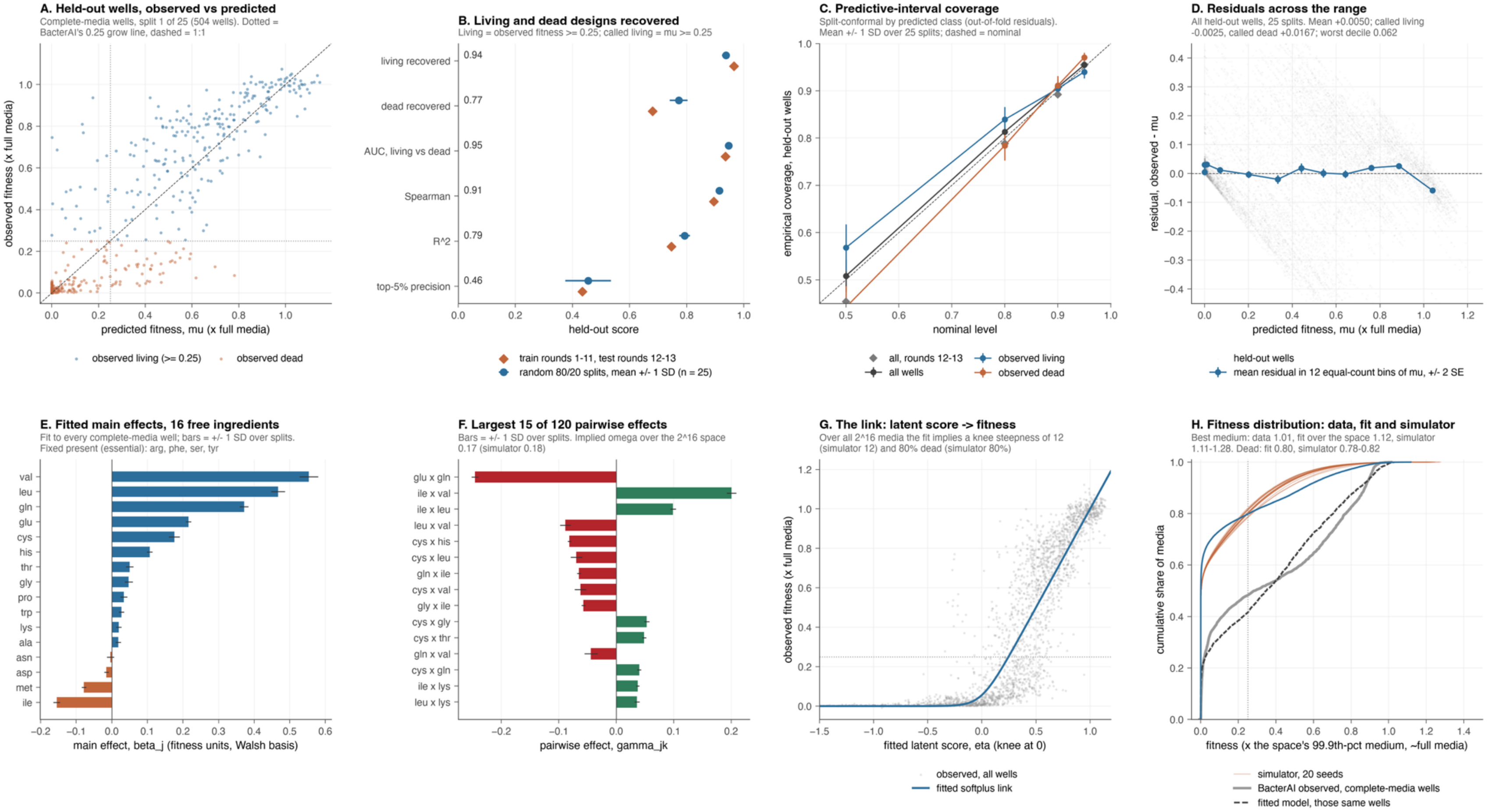

*Figure 3. The simulator's growth model reproduces wet lab observations from* S. gordonii *(1). Unless noted, scores are averages over 25 random splits, each fit on 80% of wells and tested on the other 20%. "Rounds 12–13" is a harder test: fit on BacterAI's first 11 rounds, predict its last two. A) Observed versus predicted fitness levels for one of 25 test splits. Orange points are considered dead or non-growing with fitness scores < 0.25). Most points fall in the two corners where prediction and measurement agree on growth. B) Summary scores. x: score on held-out wells (1 = perfect). Rows: share of growing media predicted to grow, share of non-growing media predicted not to grow, AUC for telling them apart, rank correlation (Spearman), $R^2$, and the share of the predicted top 5% that are truly top 5%. Blue circles = mean ± 1 SD over the 25 splits (mean printed at left); orange diamonds = the rounds-12–13 test. C) Prediction intervals. x: the interval's stated coverage (50–95%); y: the share of held-out wells that fell inside. Dashed = perfect calibration. Lines = all wells, measured-growing, and measured-non-growing (± 1 SD over splits); grey diamonds = rounds 12–13. D) D. Residuals. x: predicted fitness; y: measured minus predicted. Grey = individual held-out wells. Blue = average residual in each of 12 equal-count bins of predicted fitness, ± 2 SE. A flat line at zero means no systematic over- or under-prediction anywhere in the range. The diagonal edge at lower left comes from the floor: a medium can't measure below zero growth. .E) estimated main and F) and pairwise effects from the*

*landscape model with +/- 1 SD (horizontal bars). x: each ingredient's estimated effect on the growth score (positive = helps growth). Bars = fit to all wells; whiskers = ± 1 SD over splits. Interactions account for about 17% of the variation across the space; the simulator uses 18%. G) The no-growth floor. x: the model's growth score for each well; y: measured fitness. Grey = all wells; blue = the fitted curve, flat at zero below the knee and rising above it. Dotted = the 0.25 grow line. The simulator uses the same knee steepness (12) and gives the same share of non-growing media (80%). H) Fitness across all media. x: fitness; y: cumulative share of media at or below that fitness. Grey = Dama et. al.’s measured wells; dashed = the model's predictions for those same wells; blue = the model's predictions for all 65,536 media; orange = 20 landscapes drawn by the simulator. BacterAI's wells are dominated by growers because its sampling targeted them, which is why they sit far right of the whole-space curves. The simulator's landscapes match the fit's dead share (78–82% vs 80%) and best medium (1.11–1.28 vs 1.12), with slightly fewer moderately good media than the fit.*

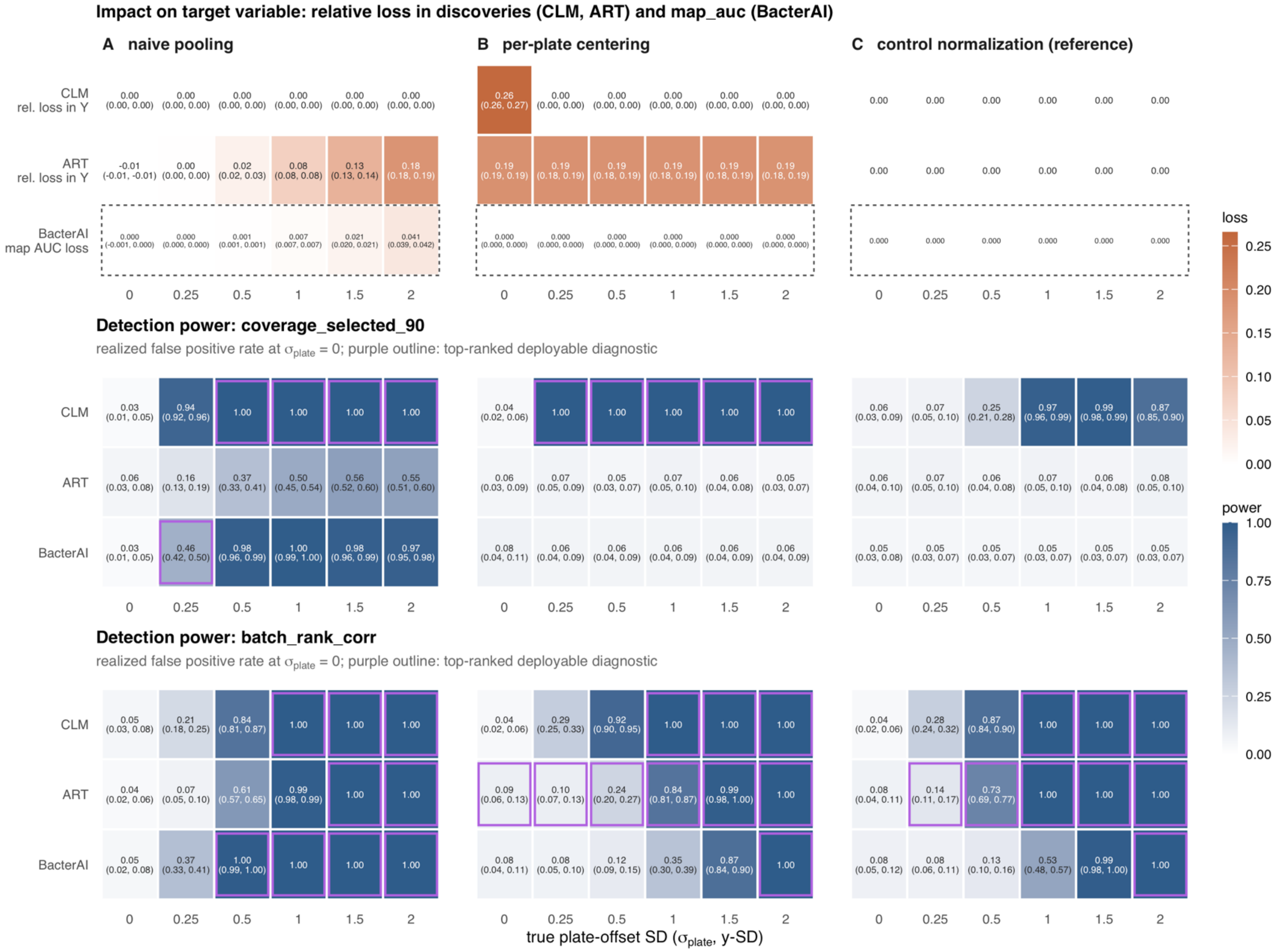

*Figure 4. Target variable loss and detection power of plate offsets across surrogates and data-aggregation methods. Tiles show each learner-acquisition model (rows) against the true plate-offset SD (σ_plate, x axis), over 500 simulated campaigns of 3,360 wells.*

*Facets are the aggregation method: (A) naive pooling, (B) per-plate centering, (C) control normalization. Top (orange): Loss relative to C in discoveries for CLM and ART, and the loss in grow/no-grow map AUC for BacterAI (dashed box). Middle and bottom (blue): detection rate of two deployable diagnostics, coverage_selected_90 and batch_rank_corr ($\alpha = 0.05$). The $\sigma_{plate} = 0$ column is each diagnostic's false-positive rate. Purple outlines mark configurations where that diagnostic ranked first among the core panel of ten deployable diagnostics. Loss tiles show the median and 95% bootstrap CI, and power tiles show the detection rate and 95% bootstrap CI; color scales are shared within each row.*

# Supporting Information

## *S1. Wet-lab data motivating this study*

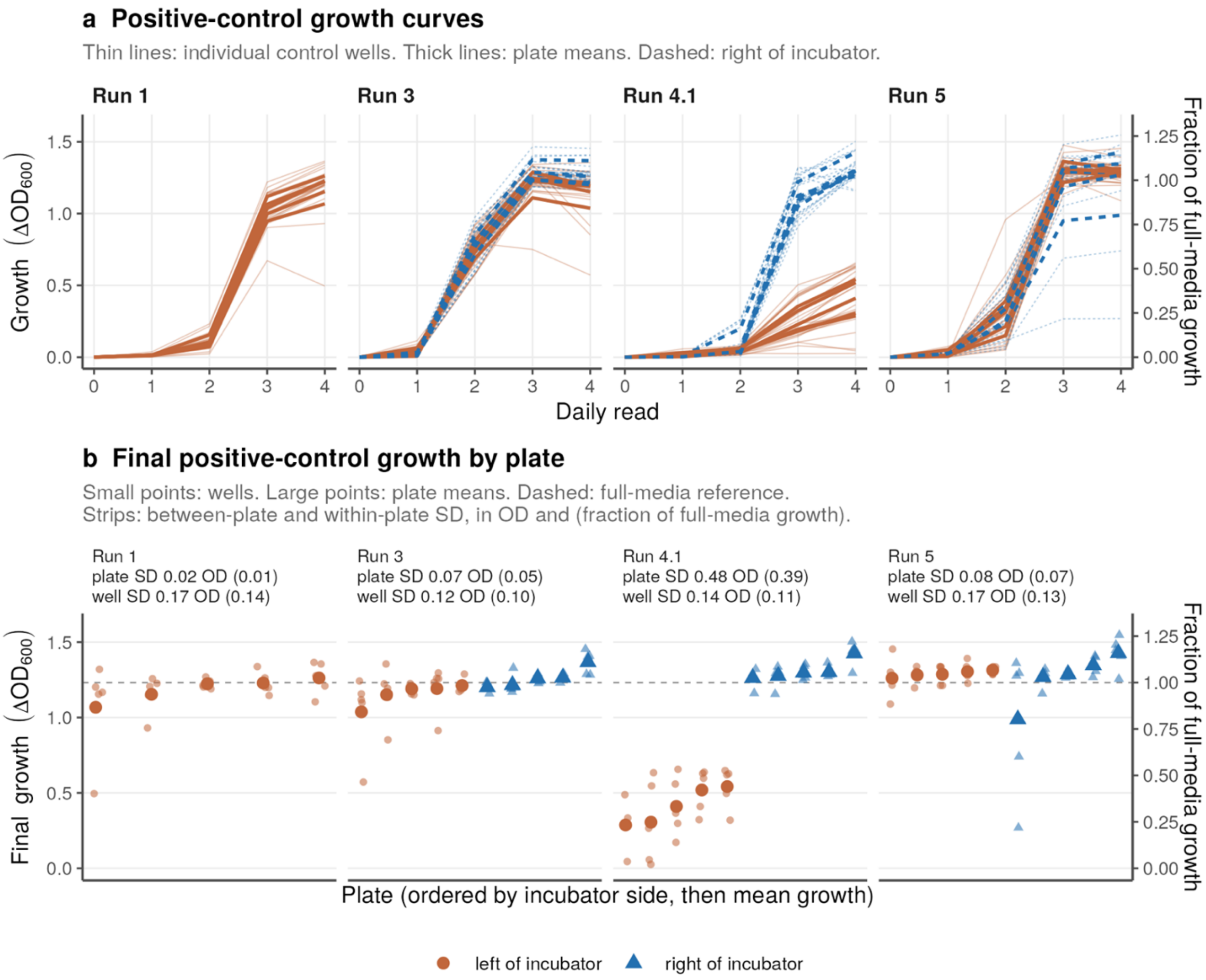

*Figure S1. Plate offsets in a wet-lab autonomous campaign with Pseudomonas putida JE3959 (data courtesy of Bram Stone, PNNL). The data are from full-media positive-control wells, five per plate, incubated and read in a Tecan plate reader. The controls are the same medium on every plate, so differences between plates are plate offsets, not biology. Growth is the cumulative $\Delta OD_{600}$ since inoculation, and color shows incubator side. (a) Control-well growth curves (thin lines) and plate means (thick lines). The right-hand axis is for reference only: it rescales $\Delta OD_{600}$ by the mean final control growth in runs 1, 3 and 5 (1.23 OD), the runs without a known fault. (b) Final growth by plate, for wells (small points) and plate means (large points). Panel headings give between-plate and within-plate SDs. In run 4.1, evaporation on the left side of the incubator held those plates to 0.25–0.45 of full-media growth.*

## *S2. Simulated growth landscape and assay*

Indices are as follows, identical to Supporting Information S3: design $n$ in the candidate pool $\mathcal{P}$, ingredient $j$ (and $k$ for its pair partner), well (observation) $i$, plate $p$, cycle $c = 0, \ldots, C - 1$, and campaign $(r, m, s)$ for scenario, learner and seed. A scenario $r$ is one plate-offset SD $\sigma_{\text{plate}}$ crossed with one aggregation method $a$. Every random quantity in the landscape (Eqs. A2–A3) is drawn once per seed $s$ and shared by all scenarios and learners on that seed; plate offsets (Eq. A8) are drawn once per plate before the loop starts and shared by the three aggregation methods.

*Table S.2.1. Equations of the simulated landscape and assay, in the order they are applied. Values marked † were estimated in a validation exercise that fit the model to previously published wet-lab growth data for Streptococcus gordonii (Dama et al., 2023); results of that exercise are shown in Figure 2 of the main manuscript. Unmarked values are design choices of this study.*

| Process | Eq. No. | Equation | Description | Parameter value(s) in landscape |
| --- | --- | --- | --- | --- |
| **Design space** | | | | |
| **Medium** | (A1) | $z_{nj} = 2x_{nj} - 1, \quad x_{nj} \in \{0,1\}, \quad n \in \mathcal{P} = \{0,1\}^d$ | Each medium is a recipe in which each non-essential amino acid is present ($x = 1$) or absent ($x = 0$); the four essential amino acids are in every medium. The $\pm 1$ coding keeps individual and pairwise effects separable | $d = 16$; $N = \lvert\mathcal{P}\rvert = 2^{16} = 65{,}536$; $\lvert\mathcal{H}\rvert = 500$ held out |
| **True growth** | | | | |
| **Single-ingredient effects** | (A2) | $\beta_j \sim \mathcal{N}\left(\bar{\beta},\, \tau_{\text{main}}^2\right)$ | How much adding amino acid $j$ on its own raises or lowers growth; a positive mean means most additions help | $\bar{\beta} = 0.6$†; $\tau_{\text{main}}^2 = 1$ |
| **Pairwise interactions** | (A3) | $\gamma_{jk} = a_{jk}\, \tau_{\text{pair}}\, \tilde{\gamma}_{jk}, \quad a_{jk} \sim \text{Bernoulli}\left(p_{\text{pair}}\right), \quad \tilde{\gamma}_{jk} \sim \mathcal{N}(0,1)$ | A random subset of amino-acid pairs act synergistically or antagonistically; all other pairs have no joint effect | $p_{\text{pair}} = 0.15$ |
| **Interaction share** | (A4) | $\omega = \frac{\text{Var}_{\mathcal{P}}\left(\sum_{j<k} \gamma_{jk} z_{nj} z_{nk}\right)}{\text{Var}_{\mathcal{P}}\left(\sum_j \beta_j z_{nj}\right) + \text{Var}_{\mathcal{P}}\left(\sum_{j<k} \gamma_{jk} z_{nj} z_{nk}\right)}$ | Sets how strong interactions are: $\tau_{\text{pair}}$ is solved so that pairs account for a fixed share of the variation in the growth score across all media | $\omega = 0.18$† (fit: 0.175) |
| **Growth score** | (A5) | $\eta_n = \sum_{j=1}^{d} \beta_j\, z_{nj} + \sum_{j<k} \gamma_{jk}\, z_{nj} z_{nk}, \qquad u_n = \frac{\eta_n - \bar{\eta}}{s_\eta}$ | Combines individual and pairwise effects into one latent score per medium, then standardizes it across all media | — |
| **Growth floor** | (A6) | $G_n = \frac{1}{\lambda\, G_{\text{ref}}} \ln\left[1 + e^{\lambda (u_n - u_0)}\right]$ | Converts the score into terminal growth (fitness): media whose score falls below the threshold $u_0$ do not grow, and above it growth rises in proportion to the score with no ceiling (a global-epistasis link) | $\lambda = 12$† (fit: 12.3); $u_0$ = 58th percentile of $u$, set so the non-growing share matches the fit (≈80%)†; $G_{\text{ref}}$ sets the 99.9th-percentile medium to $G = 1$; ≈80% of media have $G < 0.25$† |
| **True growth** | (A7) | $y_n = \frac{G_n - \bar{G}}{s_G}$ | Noise-free growth on the standardized scale; what a medium would produce with perfect measurement. All assay terms below are in these SD units | Mean 0, SD 1 over $\mathcal{P}$ |
| **Sources of uncertainty** | | | | |

| **Process** | **Eq. No.** | **Equation** | **Description** | **Parameter value(s) in landscape** |
| --- | --- | --- | --- | --- |
| **Plate layout** | | $p(i) \in \{7c+1,\ldots,7c+7\}$ for every well $i$ measured in cycle $c$ | Each cycle’s batch is shuffled at random across seven 48-well plates; each plate also carries three full-media control wells that do not count toward the budget | $q = 336$ wells per cycle; 48 per plate; 3 controls per plate; 70 plates per campaign |
| **Plate offset** | (A8) | $b_p \sim \mathcal{N}\left(0,\ \sigma_{\text{plate}}^2\right)$ | Apply sources of uncertainty: one shift shared by every well on a plate, standing in for anything that makes whole plates differ (temperature or oxygen gradients, contamination, plate lot) | $\sigma_{\text{plate}}$ = 0, 0.25, 0.5, 1.0, 1.5 or 2.0 (varied across scenarios) |
| **Well noise** | (A9) | $\varepsilon_i \sim \mathcal{N}(0,\ \sigma_0^2)$ | Apply sources of uncertainty: independent well-to-well measurement error (pipetting, reader noise) | $\sigma_0 = 0.365$ (half the earlier fault-B dose of 0.730; not fitted) |
| **Inactive terms** | | $b_{t(i)} \sim \mathcal{N}(0, \sigma_{\text{tech}}^2); \quad \dfrac{\Delta}{C-1}\, c\, z_{nj^*}; \quad \sigma_0\, e^{\varphi y_n}$ | Available in the simulator but switched off in this study: a technician offset, gradual degradation of one ingredient’s stock, and noise that grows with the mean | $\sigma_{\text{tech}} = 0$; $\Delta = 0$; $\varphi = 0$ |
| **Resultant observations** | | | | |
| **Observed growth** | (A10) | $y_i^{\text{obs}} = y_{n(i)} + b_{p(i)} + \varepsilon_i$ | What the plate reader returns for well $i$: true growth of its medium, plus its plate’s shift, plus its own noise. Control wells follow the same equation with $n(i)$ = full medium | — |
| **Data passed to learner** | (A11) | $\tilde{y}_i = \begin{cases} y_i^{\text{obs}} & \text{naive pooling} \\ y_i^{\text{obs}} - \bar{y}_{p(i)} & \text{center per plate} \\ y_i^{\text{obs}} - \bar{y}_{p(i)}^{\text{ctl}} & \text{normalize to control} \end{cases}$ | The aggregation step a scientist or agent applies before refitting: pass the data unchanged, subtract each plate’s mean, or subtract the mean of its three control wells | 3 methods $a$; 18 scenarios $r$ |
| **Target variables** | | | | |
| **Discoveries** | (A12) | $\mathcal{D} = \left\{n \in \mathcal{P}:\ y_n \geq y_{(0.95)}\right\}, \qquad Y^{(r,m,s)} = \left\lvert \mathcal{N}^{(r,m,s)} \cap \mathcal{D} \right\rvert$ | Count of distinct media measured during the campaign that are truly among the top 5% of all media | $\lvert\mathcal{D}\rvert = 3{,}277$ |
| **Mean growth** | (A13) | $\bar{Y}^{(r,m,s)} = \frac{1}{\left\lvert \mathcal{N}^{(r,m,s)} \right\rvert} \sum_{n \in \mathcal{N}^{(r,m,s)}} y_n$ | Average true growth of the media the campaign chose to measure | — |
| **Map AUC** | (A14) | $\text{AUC}^{(r,m,s)} = \frac{1}{\lvert\mathcal{G}_1\rvert\,\lvert\mathcal{G}_0\rvert} \sum_{n \in \mathcal{G}_1} \sum_{n' \in \mathcal{G}_0} \mathbb{1}\left[\hat{\mu}_n > \hat{\mu}_{n'}\right]$ | Probability that the final model ranks a randomly chosen growing medium above a randomly chosen non-growing one, over every medium in the space | Growing: $G_n \geq 0.25$ |

*Table A2. Symbols used in Table S.2.1. Indices shared with Supporting Information S3 are defined identically there.*

| Symbol | Definition |
| --- | --- |
| $n,\ n'$ | Medium (design) in the candidate pool $\mathcal{P}$ |
| $j,\ k$ | Non-essential amino acid (ingredient), $j, k = 1, \ldots, d$ |
| $i$ | Well (one observation) within a campaign |
| $n(i)$ | Medium measured in well $i$ |
| $p,\ p(i)$ | Plate; the plate well $i$ was run on |
| $c,\ C$ | Cycle, $c = 0, \ldots, C - 1$; number of cycles ($C = 10$) |
| $r,\ m,\ s$ | Scenario ($\sigma_{\text{plate}} \times a$), learner, seed |
| $a$ | Aggregation method applied before fitting |
| $x_{nj},\ z_{nj}$ | Presence (1) or absence (0) of amino acid $j$ in medium $n$; the same in $\pm 1$ coding |
| $d,\ N$ | Number of non-essential amino acids; number of media, $N = 2^d$ |
| $\mathcal{P},\ \mathcal{H}$ | All candidate media; the fixed held-out subset, never selectable |
| $\beta_j$ | Effect of amino acid $j$ on the growth score |
| $\bar{\beta},\ \tau^2_{\text{main}}$ | Mean and variance of the single-ingredient effects |
| $\gamma_{jk}$ | Interaction between amino acids $j$ and $k$ |
| $a_{jk},\ p_{\text{pair}}$ | Indicator that pair $(j, k)$ interacts; probability a pair interacts |
| $\tilde{\gamma}_{jk},\ \tau_{\text{pair}}$ | Unit-variance interaction draw; the scale solved to hit $\omega$ |
| $\omega$ | Share of growth-score variance carried by pairwise interactions |
| $\text{Var}_{\mathcal{P}}(\cdot)$ | Variance across all media in $\mathcal{P}$ |
| $\eta_n$ | Latent growth score of medium $n$ |
| $u_n;\ \bar{\eta},\ s_\eta$ | Standardized growth score; mean and SD of $\eta$ over $\mathcal{P}$ |
| $G_n$ | Terminal growth (fitness) of medium $n$, as a fraction of the 99.9th-percentile medium |
| $\lambda$ | Steepness of the switch from no growth to growth |
| $u_0$ | Growth threshold on the standardized score |
| $G_{\text{ref}}$ | Scaling constant that sets the 99.9th-percentile medium to $G = 1$ |
| $y_n;\ \bar{G},\ s_G$ | True growth (standardized); mean and SD of $G$ over $\mathcal{P}$ |
| $q$ | Wells per cycle (experimental budget per cycle) |
| $b_p,\ \sigma_{\text{plate}}$ | Offset shared by all wells on plate $p$; its SD |
| $\varepsilon_i,\ \sigma_0$ | Independent noise in well $i$; its SD |
| $b_{t(i)},\ \sigma_{\text{tech}}$ | Technician offset and its SD (inactive) |
| $\Delta,\ j^*$ | Total drift in one ingredient’s effect over the campaign; the degrading ingredient (inactive) |
| $\varphi$ | Rate at which noise SD grows with true growth (inactive) |
| $y_i^{\text{obs}}$ | Observed growth in well $i$ |
| $\tilde{y}_i$ | Observation after aggregation, as passed to the learner |
| $\bar{y}_p,\ \bar{y}_p^{\text{ctl}}$ | Mean of the experimental wells on plate $p$; mean of its three control wells |
| $y_{(0.95)}$ | 95th percentile of $y_n$ over $\mathcal{P}$ |
| $\mathcal{D}$ | Discovery set: the top 5% of media by true growth |
| $\mathcal{N}^{(r,m,s)}$ | Distinct media measured by campaign $(r, m, s)$ over all $C$ cycles |
| $Y,\ \bar{Y}$ | Discovery count; mean true growth of measured media |
| $\mathcal{G}_1,\ \mathcal{G}_0$ | Media that grow ($G_n \geq 0.25$) and that do not |
| $\hat{\mu}_n$ | Final model’s prediction for medium $n$ (fit on all $C$ cycles) |

| Symbol | Definition |
| --- | --- |
| $\mathbb{1}[\cdot]$ | Indicator, 1 if the condition holds and 0 otherwise |

## *S3. Diagnostic statistics and per-cycle diagnostic performance*

Every statistic was computed on one campaign, defined by scenario $r$, learner $m$ and seed $s$, at cycle $c$. The superscript $(r, m, s)$ is suppressed except where a statistic pools or pairs across campaigns. Predictions $\mu_{n,c}$ and $\sigma_{n,c}$ are those recorded at cycle $c$, from the fit on data through cycle $c - 1$. Critical values $\hat{\theta}$ are the split-sample calibrated values; the numeric thresholds are the community rules of thumb.

*Table S.3.1. Diagnostic statistics, equations, and triggering criteria.*

| Category | Statistic | Equation | Triggered when |
| --- | --- | --- | --- |
| **Coverage statistics** | Coverage at nominal level $\alpha$ (D1) [O] | $\mathrm{Cov}_c(\alpha; \mathcal{R}) = \frac{1}{\lvert\mathcal{R}\rvert} \sum_{n \in \mathcal{R}} \mathbb{1}\left[\lvert v_n - \mu_{n,c} \rvert \leq z_\alpha \, s_{n,c}\right], \quad \alpha \in \mathcal{A}_4$, with $\mathcal{R} = \mathcal{H}$ | $\lvert\mathrm{Cov}_c(0.90; \mathcal{H}) - 0.90\rvert > 0.05$; other levels outside $\left[\hat{\theta}^{\mathrm{lo}}, \hat{\theta}^{\mathrm{hi}}\right]$ |
| | Interval ECE (D3) [D, O] | $\mathrm{ECE}_c = \frac{1}{\lvert\mathcal{A}_{19}\rvert} \sum_{\alpha \in \mathcal{A}_{19}} \lvert\mathrm{Cov}_c(\alpha; \mathcal{R}) - \alpha\rvert$ | $\mathrm{ECE}_c > 0.05$ |
| | PIT–KS distance (D4) [D, O] | $u_{n,c} = \Phi\left(\frac{v_n - \mu_{n,c}}{s_{n,c}}\right), \qquad \mathrm{KS}_c = \sup_u \left\lvert \hat{F}_c(u) - u \right\rvert$ | $p_{\mathrm{KS},c} < 0.05$; $\mathrm{KS}_c > \hat{\theta}$ |
| | Gaussian CRPS (D5) [D, O] | $\mathrm{CRPS}_c = \frac{1}{\lvert\mathcal{R}\rvert} \sum_{n \in \mathcal{R}} s_{n,c} \left[w_{n,c}\left(2\Phi(w_{n,c}) - 1\right) + 2\phi(w_{n,c}) - 1/\sqrt{\pi}\right]$ (with $w_{n,c}$ as in Table B2) | $\mathrm{CRPS}_c > \hat{\theta}$ |
| | ECE within $\sigma$ quartiles, max (D6) [D, O] | $\mathrm{ECE}_c^{\max} = \max_b \mathrm{ECE}_{c,b}$, where $\mathrm{ECE}_{c,b}$ is $\mathrm{ECE}_c$ restricted to $\mathcal{R}_{c,b}$ | $\mathrm{ECE}_c^{\max} > \hat{\theta}$ |
| | ECE within $\sigma$ quartiles, spread (D6) [D, O] | $\mathrm{ECE}_c^{\mathrm{spr}} = \max_b \mathrm{ECE}_{c,b} - \min_b \mathrm{ECE}_{c,b}$ | $\mathrm{ECE}_c^{\mathrm{spr}} > \hat{\theta}$ |
| **Uncertainty checks** | Selected-batch coverage at $\alpha$ (D2) [D, O] | $\mathrm{Cov}_c(\alpha; \mathcal{B}_c)$, as in D1 with $\mathcal{R} = \mathcal{B}_c$ in both pairings | $\lvert\mathrm{Cov}_c(0.90; \mathcal{B}_c) - 0.90\rvert > 0.05$; other levels outside $\left[\hat{\theta}^{\mathrm{lo}}, \hat{\theta}^{\mathrm{hi}}\right]$ |
| | Batch best inside its own 90% interval (D8) [D, O] | $H_c = \mathbb{1}\left[\lvert v_{i^*} - \mu_{i^*,c} \rvert \leq z_{0.90} \, s_{i^*,c}\right], \quad i^* = \mathrm{argmax}_{i \in \mathcal{B}_c} \tilde{y}_i; \qquad \overline{H}_c = \frac{1}{S} \sum_{s=1}^{S} H_c^{(r,m,s)}$ | $H_c = 0$ per campaign; $\overline{H}_c < \hat{\theta}$ across seeds |
| | Sharpness trend (D10) [D, O] | $\hat{\beta}_c = \frac{\sum_{c'=1}^{c} (c' - \overline{c})\left(\overline{s}_{c'} - \overline{\overline{s}}\right)}{\sum_{c'=1}^{c} (c' - \overline{c})^2}, \qquad \overline{s}_{c'} = \frac{1}{\lvert\mathcal{H}\rvert} \sum_{n \in \mathcal{H}} s_{n,c'}$ (holdout set in both pairings) | $\hat{\beta}_c < 0$ while $\mathrm{Cov}_c(0.90)$ falls (sharpening while degrading) |
| | Variance-component drift (D11) | $\mathrm{Drift}_c = \frac{1}{G} \sum_{g=1}^{G} \frac{\lvert \psi_{g,c} - \psi_{g,c_0} \rvert}{\max\left(\lvert \psi_{g,c_0} \rvert, \, 10^{-8}\right)}$ | $\mathrm{Drift}_c > \hat{\theta}$. Not computed in this study: defined only when variance components are estimated |
| | Variance-component oscillation (D11) | $\mathrm{Osc}_c = \frac{1}{G} \sum_{g=1}^{G} \frac{1}{\lvert\mathcal{F}_c\rvert - 1} \sum_{\ell=2}^{\lvert\mathcal{F}_c\rvert} \frac{\lvert \psi_{g,c_\ell} - \psi_{g,c_{\ell-1}} \rvert}{\max\left(\lvert \psi_{g,c_0} \rvert, \, 10^{-8}\right)}$ | $\mathrm{Osc}_c > \hat{\theta}$. Not computed in this study (as above) |
| **Ranking fidelity** | Within-batch rank correlation (D7) | $\rho_c^{\mathcal{B}} = \mathrm{Spearman}\left(\{\mu_{i,c}\}_{i \in \mathcal{B}_c}, \, \{y_i^{\mathrm{obs}}\}_{i \in \mathcal{B}_c}\right)$ | $\rho_c^{\mathcal{B}} < \hat{\theta}$ |
| | Top-$K$ precision (D13) | $\mathrm{Prec}_c = \frac{\left\lvert \mathcal{T}_K(\mu) \cap \mathcal{T}_K\left(y^{\mathrm{obs}}\right) \right\rvert}{K}, \qquad K = \min(\max(\lceil 0.10 \, q \rceil, 1), \, q)$ | $\mathrm{Prec}_c < \hat{\theta}$ |

| Category | Statistic | Equation | Triggered when |
| --- | --- | --- | --- |
| | Prospective rank correlation (D14) | $\rho_c^{\text{pro}} = \text{Spearman}\left(\{\mu_{i,c'}\},\ \{y_i^{\text{obs}}\}\right)$ over $i \in \mathcal{B}_{c'}$, $c' = 1, \ldots, c$ | $\rho_c^{\text{pro}} < \hat{\theta}$ |
| **Exploration geometry** | Dimension starvation (D12) | $A_c = \min_{j=1,\ldots,d} \min\left(\overline{x}_{j,c},\ 1 - \overline{x}_{j,c}\right), \qquad \overline{x}_{j,c} = \frac{1}{\lvert\mathcal{M}_c\rvert} \sum_{i \in \mathcal{M}_c} x_{ij}$ | $A_c < \hat{\theta}$ (an ingredient frozen near 0 or 1) |
| | Within-batch nearest-neighbor distance | $\delta_c^{\mathcal{B}} = \frac{1}{q} \sum_{i \in \mathcal{B}_c} \min_{i' \in \mathcal{B}_c,\, i' \neq i} \text{Ham}(\mathbf{x}_i, \mathbf{x}_{i'})$ | Covariate; no trigger. In ingredients (0 to $d$); small values indicate design collapse |
| | Batch-to-history nearest-neighbor distance | $\delta_c^{\mathcal{M}} = \frac{1}{q} \sum_{i \in \mathcal{B}_c} \min_{i' \in \mathcal{M}_{c-1}} \text{Ham}(\mathbf{x}_i, \mathbf{x}_{i'})$ | Covariate; no trigger. In ingredients (0 to $d$); undefined at $c = 0$ |
| **Outcome trajectory** | Improvement gap (D9) [D] | $\Delta_c^{\text{imp}} = \left(\max_{i \in \mathcal{B}_c} \tilde{y}_i - \tilde{I}_{c-1}\right) - \left(\max_{i \in \mathcal{B}_c} \mu_{i,c} - \tilde{I}_{c-1}\right)$ | $\Delta_c^{\text{imp}} < \hat{\theta}$ (batch under-delivers on its promise) |
| | Incumbent stall (D15) | $\text{Stall}_c = I_c - I_{\max(c-h,\, c_{\min})}, \qquad h = 3$ | $\text{Stall}_c \leq \hat{\theta}$ jointly with low $A_c$ or $\delta_c^{\mathcal{B}}$ |
| | Regret vs. baseline (D16) | $\text{Reg}_c = I_c^{\text{base},(r,s)} - I_c^{(r,m,s)}$ | $\text{Reg}_c > 0$, sustained over cycles |

*Table S.3.2. Symbols and indices used in Tables A1 and B1.*

| Symbol | Definition |
| --- | --- |
| $r$ | Scenario: one plate-offset SD $\sigma_{\text{plate}}$ crossed with one aggregation method (Supporting Information 2) |
| $m$ | Learner (method) |
| $s$ | Seed (replicate), $s = 1, \ldots, S$ |
| $c$ | Cycle. Batches are measured at $c = 0, \ldots, C - 1$ (cycle 0 is uniform at random, except under BacterAI’s cold start; Section 2.5); the holdout is scored after each refit, $c = 1, \ldots, C$; $c'$ is a running cycle index $\leq c$ |
| $n$ | Design in the candidate pool $\mathcal{P}$ |
| $i$ | Measured design (observation) within a campaign |
| $j$ | Ingredient (input bit), $j = 1, \ldots, d$, with $d = 16$ |
| $b$ | Quartile bin of $\sigma$ on the holdout set, $b = 1, \ldots, 4$ |
| $g$ | Estimated variance component, $g = 1, \ldots, G$ |
| $\ell$ | Position in the ordered set of fitted cycles $\mathcal{F}_c$ |
| $\alpha$ | Nominal central-interval level |
| $\mathcal{A}_4$ | Reported levels $\{0.50, 0.80, 0.90, 0.95\}$ |
| $\mathcal{A}_{19}$ | ECE grid $\{0.05, 0.10, \ldots, 0.95\}$ (19 levels) |
| $z_\alpha$ | Two-sided Gaussian critical value, $\Phi^{-1}(1 + \alpha/2)$; $z_{0.90} = 1.645$ |
| $\Phi,\ \phi$ | Standard normal CDF and density |
| $\mathcal{H}$ | Fixed holdout set of pool designs, identical across cycles and never measured |
| $\mathcal{R}$ | Scoring set: $\mathcal{B}_c$ (deployable) or $\mathcal{H}$ (oracle) |
| $v_n, s_{n,c}$ | Scored target and predictive SD: $\left(\tilde{y}_i,\ \sigma_{i,c}^{\text{pred}}\right)$ deployable, $\left(y_n,\ \sigma_{n,c}^{\text{epi}}\right)$ oracle |
| $\tilde{y}_i$ | Observation after plate aggregation, as passed to the learner (Supporting Information 2, Eq. A11) |
| $\mathcal{R}_{c,b}$ | Designs of $\mathcal{R}$ in quartile bin $b$ of $s_{n,c}$ (bins with fewer than 10 designs dropped) |

| Symbol | Definition |
| --- | --- |
| $\mathcal{B}_c$ | Batch selected by the acquisition at cycle $c$; $q = \lvert\mathcal{B}_c\rvert = 336$ |
| $\mathcal{M}_c$ | Measured history through cycle $c$, $\bigcup_{c' \le c} \mathcal{B}_{c'}$ |
| $y_n$ | True standardized growth of design $n$ (noise-free landscape) |
| $y_i^{\text{obs}}$ | Observed growth of measured design $i$ |
| $\mu_{n,c}$ | Predicted mean for design $n$ at cycle $c$ (fit through $c - 1$) |
| $\sigma_{n,c}^{\text{epi}}$ | Epistemic predictive SD (uncertainty about $y_n$) |
| $\sigma_{n,c}^{\text{pred}}$ | Full predictive SD, epistemic plus assay noise (uncertainty about $y^{\text{obs}}$) |
| $\overline{s}_{c'}$, $\overline{\overline{s}}$ | Mean $s$ over $\mathcal{H}$ at cycle $c'$; average of $\overline{s}_{c'}$ over $c' = 1, \ldots, c$ |
| $\overline{c}$ | Mean of the cycle indices $1, \ldots, c$ |
| $u_{n,c}$ | Probability integral transform (PIT) value |
| $\hat{F}_c$ | Empirical CDF of $\{u_{n,c}\}_{n \in \mathcal{R}}$ |
| $p_{\text{KS},c}$ | Kolmogorov–Smirnov p-value against Uniform(0,1) |
| $w_{n,c}$ | Standardized residual $(v_n - \mu_{n,c})/s_{n,c}$ |
| $\psi_{g,c}$ | Estimate of variance component $g$ at cycle $c$ |
| $\mathcal{F}_c$ | Ordered cycles $c_0 < c_1 < \cdots \le c$ with fitted variance components (estimate mode only) |
| $\mathcal{T}_K(\cdot)$ | The $K$ designs in $\mathcal{B}_c$ ranked highest by the given quantity |
| $K$ | Top-$K$ size, 10% of the batch |
| $\mathbf{x}_i$, $x_{ij}$ | Binary design vector in $\{0,1\}^d$; its $j$-th bit |
| $\overline{x}_{j,c}$ | Fraction of measured designs containing ingredient $j$ |
| $\text{Ham}(\cdot,\cdot)$ | Hamming distance on the 0/1 coding: the number of ingredients that differ (not normalized by $d$) |
| $I_c$, $\tilde{I}_c$ | Incumbent: best observed growth through cycle $c$, $\max_{i \in \mathcal{M}_c} y_i^{\text{obs}}$; the same on the aggregated scale, $\max_{i \in \mathcal{M}_c} \tilde{y}_i$ |
| $I_c^{\text{base},(r,s)}$ | Incumbent of the paired uniform-acquisition baseline on the same scenario and seed |
| $h$ | Trailing window for the stall statistic (cycles) |
| $c_{\min}$ | First measured cycle |
| $\hat{\theta}$, $\hat{\theta}^{\text{lo}}$, $\hat{\theta}^{\text{hi}}$ | Split-sample calibrated critical value(s) for the statistic |
| $\mathbb{1}[\cdot]$ | Indicator, 1 if the condition holds and 0 otherwise |

## *S4. Additional Data and Results*

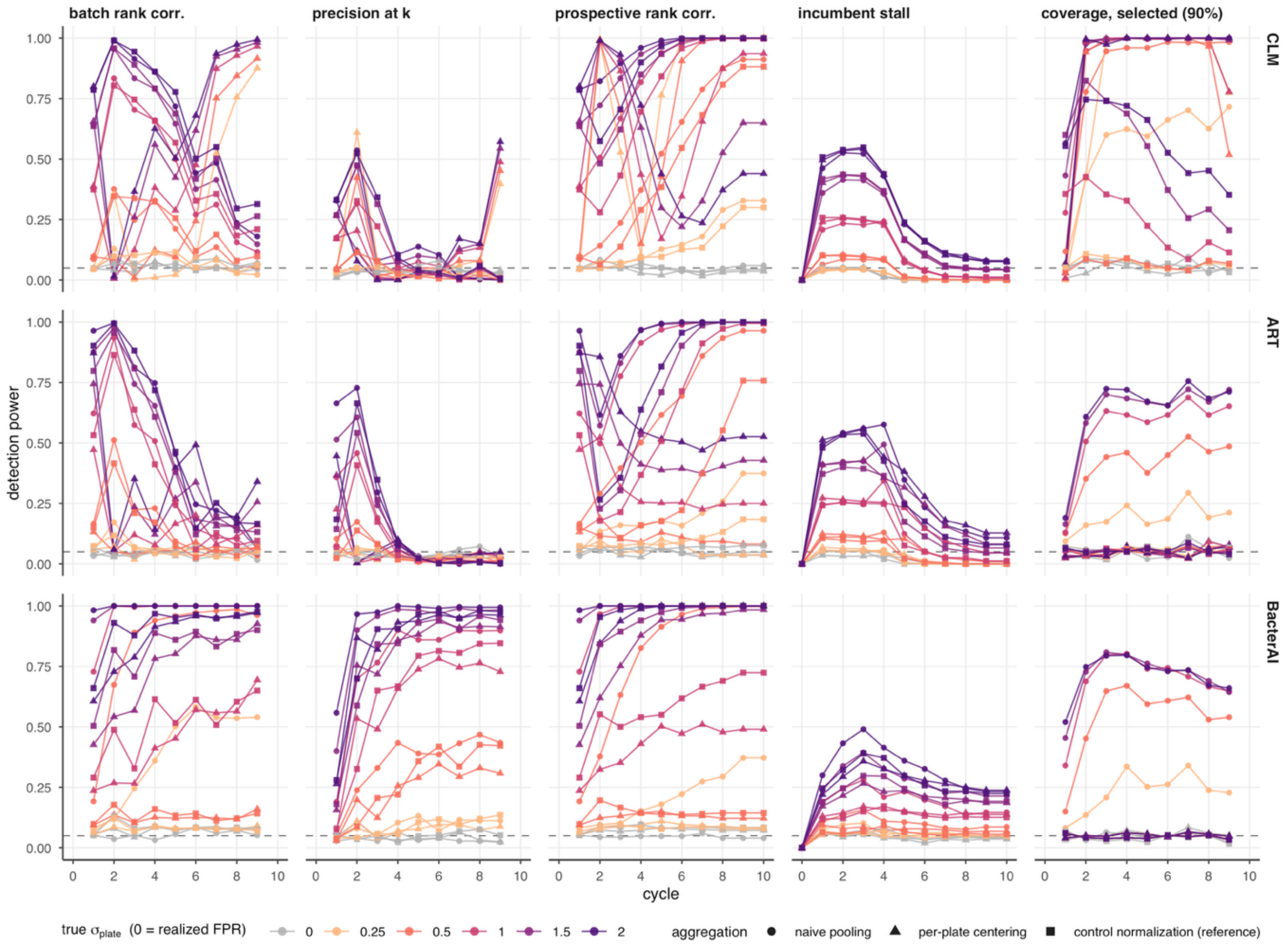

*Figure S.4.1. Diagnostic detection power (y axis, calculated as the proportion of simulation runs which triggered the statistic) versus true plate offset (colors) across aggregation methods (symbols) and model architectures (rows) for the top-five performing diagnostics.*

A table of diagnostic performance per scenario per cycle is available online at *https://github.com/mkapur-pnnl/sdl-offsets-trust/blob/main/results/plate_diagnostic_power_by_cycle.csv* (this repository will remain private until the manuscript accepted in peer-reviewed journal)